\documentclass[aps,reprint,10pt,superscriptaddress,floatfix]{revtex4-2}
\usepackage[utf8]{inputenc}
\usepackage[T1]{fontenc}
\usepackage{lmodern}
\usepackage{amsmath,amssymb,bm}
\usepackage{graphicx}
\usepackage{xcolor}
\usepackage[colorlinks=true,linkcolor=blue,citecolor=blue,urlcolor=blue]{hyperref}
\newcommand{\pc}{p_{\mathrm{c}}}
\newcommand{\ps}{p^{*}}
\newcommand{\pd}{p_{\mathrm{d}}}
\newcommand{\Dmin}{\Delta_{\min}}
\newcommand{\Dd}{\Delta_{\mathrm{d}}}
\newcommand{\Dc}{\Delta_{\mathrm{c}}}
\newcommand{\dH}{d_{\mathrm{H}}}
\newcommand{\SE}{S_{\mathrm{E}}}
\newcommand{\Sp}{S_{\mathrm{pred}}}
\newcommand{\Ps}{P_{\mathrm{succ}}}
\newcommand{\Pf}{P_{\mathrm{fail}}}
\newcommand{\wm}{w_{\min}}
\begin{document}
\title{Nonmonotonic Annealing from Two Gap Scales in Kerr-Cat Quantum Annealers}
\author{Yaocheng Chen}
\email[Corresponding author: ]{yaochengchen@usp.br}
\affiliation{Instituto de Astronomia, Geof\'{\i}sica e Ci\^encias Atmosf\'ericas, Universidade de S\~ao Paulo, S\~ao Paulo, SP, Brazil}
\author{Jiapei Zhuang}
\email[Scientific inquiries: ]{jpzhuangphy@gmail.com}
\affiliation{Quantum Science Center of Guangdong-Hong Kong-Macao Greater Bay Area, Shenzhen 518045, China}

\begin{abstract}
Avoided crossings in Kerr-cat quantum annealers are governed not by a single minimum gap, but by two gap scales: the pump driving the crossing also enlarges the cats and exponentially suppresses tunneling. One parameter $g$ fixes the shifted minimum gap, the adiabatic exponent, and a two-level mixing floor $\wm(g)$ causing nonmonotonic annealing: at $g=0.10$, a 16-fold slower sweep cuts success 40-fold ($0.36$ to $0.009$). Landscape-based semiclassical curves predict $96\%$ of 687 exact failure probabilities within a factor of two, while at present device loss slower ramps lose their advantage.
\end{abstract}
\maketitle

The run time of a quantum annealer is usually estimated from a single number---the minimum gap at the avoided crossing where two competing configurations exchange roles---via the Landau--Zener formula for a constant tunnel coupling~\cite{AlbashLidar2018}. In a Kerr-cat quantum annealer built from coupled Kerr parametric oscillators (KPOs), this premise breaks down: the pump that sweeps the network through a crossing also enlarges its cat states, exponentially suppressing the tunnel amplitude, as in any annealer whose control parameter separates the states encoding a bit. Each crossing is therefore a \emph{two-gap-scale crossing}, governed by the larger coupling where the levels cross and the smaller minimum gap further along the sweep, linked by one dimensionless parameter $g$; at present device nonlinearities most crossings have $g>1$, far from the Landau--Zener limit. The same $g$ fixes both the slow-sweep exponent and a \emph{mixing floor} $\wm(g)$ for fast sweeps, producing \emph{two-level nonmonotonic annealing} in which slower sweeps succeed less often---distinct from multi-level diabatic annealing~\cite{Somma2012PRL,Muthukrishnan2016PRX,CrossonLidar2021}. Deriving both curves directly from the classical landscape---anchored by \emph{path-uniform semiclassical tunneling}---predicts exact network sweeps without full diagonalization and shows how photon loss erodes the slow-sweep advantage in present hardware; full derivations appear in a companion paper~\cite{Long}.

A KPO encodes an Ising spin in the sign of its coherent amplitude~\cite{Goto2016SciRep,Goto2019JPSJ,Puri2017NatCommun,Nigg2017SciAdv}. Kerr cats and coupled-KPO annealers have been realized in superconducting circuits~\cite{Grimm2020Nature,Frattini2024PRX,Yamaji2025PRApplied}, while simulated bifurcation adapts the same classical network~\cite{Goto2019SciAdv,Goto2021SciAdv}. Yet existing theory remains split across regimes: single-oscillator WKB theory treats isolated double wells~\cite{DrummondKinsler1989,WielingaMilburn1993,Marthaler2007PRA,Puri2017npjQI,Ruiz2023PRA}, effective spin models approximate coupled KPOs in reduced spin spaces~\cite{Miyazaki2022PRA,Stenzel2026PRA}, and numerical studies have located network bottlenecks at configuration crossings~\cite{Companion,Paper2} without establishing the two-scale sweep law or linking the classical landscape quantitatively to multi-oscillator tunneling and lossy sweeps.

\emph{Model.}---We consider $n$ oscillators with rotating-frame Hamiltonian
\begin{align}
\hat H={}&\sum_i\Big[\tilde\Delta_i\hat n_i+\frac{Kh}{2}\hat a_i^{\dagger2}\hat a_i^2-\frac p2\big(\hat a_i^2+\hat a_i^{\dagger2}\big)\Big]\nonumber\\
&-\xi_0\sum_{i\ne j}J_{ij}\hat a_i^\dagger\hat a_j,
\label{eq:H}
\end{align}
where $p$ is the pump, $K=1$, $\xi_0=0.5$, the couplings $J_{ij}$ are uniform in $[-1,1]$ (scaled by $\sqrt{3/(n-1)}$ for $n\ge6$), the detunings are $\Delta_i=\xi_0\sum_j|J_{ij}|$ and $\tilde\Delta_i=\Delta_i+Kh$. In the scaled amplitudes $\sqrt h\,\hat a_i=\hat x_i+i\hat y_i$ the operator $h\hat H$ has a Weyl symbol $H_{\mathrm{cl}}(\bm x,\bm y)$ that does not depend on $h$, so that $h/2$ plays the role of Planck's constant; superconducting KPOs work at $h\approx0.5$--$1$. At $\bm y=0$ the symbol is the potential
\begin{equation}
V(\bm x;p)=\sum_i\Big[(\Delta_i-p)x_i^2+\frac K2x_i^4\Big]-\xi_0\,\bm x\cdot J\bm x .
\label{eq:V}
\end{equation}
Each minimum of $V$ has a definite sign pattern. Two of them, $A$ and $B$, swap their energy order at a pump $\pc$; they differ in the signs of $\dH$ oscillators, which we call flipped. We measure the depth of the crossing by $\Sp=2\SE(\pc)$, twice the tunneling action between $A$ and $B$ [Eq.~\eqref{eq:SE}], and call it deep if $\Sp\ge1$; the numbers below refer to deep crossings.

\begin{figure*}[t]
\centering
\includegraphics[width=\textwidth]{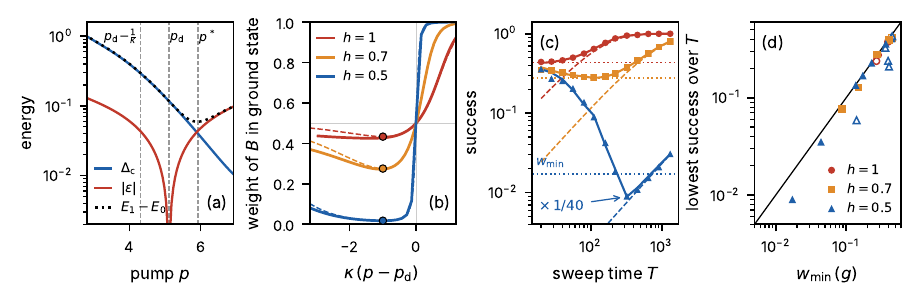}
\caption{Two-gap-scale crossing at three nonlinearities (instance \#771, a single flip; $g=2.7$, $0.73$, and $0.10$ at $h=1$, $0.7$, and $0.5$). (a) $h=1$: tunnel coupling $\Dc$, level difference $|\varepsilon|$, and gap $E_1-E_0$ from Eq.~\eqref{eq:gmh}; $\Dc(\pd)=0.118$, $\Dmin=0.059$. (b) Weight of $B$ in the ground state: exact network (solid), exponential crossing with measured $g$ (dashed), and mixing floor $\wm(g)$ of Eq.~\eqref{eq:wmin} (dots). (c) Two-level nonmonotonic annealing: exact linear sweeps from vacuum (symbols), two-level model with measured curves (solid), $\wm(g)$ (dotted), and Landau--Zener at exact $\Dmin$ (dashed); arrow marks the 40-fold drop from $T=20$ to $320$ at $h=0.5$. (d) Lowest success over $T=20$--$1300$ for deep crossings: drops by at least a factor of four in $T$ (filled) and remaining minima in this range (open).}
\label{fig:core}
\end{figure*}

\emph{Two curves and one parameter.}---We resolve the gap of a crossing into its two parts in the exact network. The vacuum connects only to even-parity states. Within the two lowest of them we diagonalize $\hat C=(\sum_{i\in F}s_i\hat x_i)(\sum_{k\notin F}s_k\hat x_k)$, where $F$ is the set of flipped oscillators and $s_i$ are the signs of $A$. Its eigenvectors $|A\rangle$ (positive eigenvalue) and $|B\rangle$ are the configuration states, as in the generalized Mulliken--Hush scheme for electron transfer~\cite{CaveNewton1996}. They define, for every pump,
\begin{equation}
\varepsilon=\langle A|\hat H|A\rangle-\langle B|\hat H|B\rangle,\qquad \Dc=2|\langle A|\hat H|B\rangle|,
\label{eq:gmh}
\end{equation}
which satisfy $(E_1-E_0)^2=\varepsilon^2+\Dc^2$ identically, without an assumed functional form [Fig.~\ref{fig:core}(a)].

The level difference vanishes at the diabatic crossing $\pd$ and changes slowly, because the two configurations hold nearly the same number of photons. The coupling falls steadily through $\pd$. Around it the curves are well represented by $\varepsilon=v(p-\pd)$ and $\Dc=\Dd e^{-\kappa(p-\pd)}$, a crossing with a coupling that changes along the sweep, of the kind known from atomic collisions~\cite{Demkov1964,NikitinUmanskii1984,VitanovGarraway1996}. Its shape is fixed by a single number,
\begin{equation}
g=\frac{\kappa\Dd}{v},
\end{equation}
the pump range $\Dd/v$ over which the levels are within the coupling of each other, in units of the decay length $1/\kappa$. The Landau--Zener crossing is $g\to0$. Two properties of the form are closed expressions in $g$. Above $\pd$ the gap keeps shrinking after the levels have crossed. Minimizing $\varepsilon^2+\Dc^2$ gives, with $W=W(2g^2)$ the Lambert function,
\begin{align}
\ps-\pd&=\frac{W}{2\kappa},\qquad v_{\mathrm{LZ}}=v\sqrt{1+W},\nonumber\\
\ln\frac{\Dd}{\Dmin}&=\frac W2-\frac12\ln\Big(1+\frac W2\Big),
\label{eq:W}
\end{align}
where $v_{\mathrm{LZ}}$ is the slope that describes the curvature of the gap at its minimum. Below $\pd$ the configurations are not separate states: the ratio $|\varepsilon|/\Dc$ never exceeds $1/(eg)$, reached at $\pd-1/\kappa$, so the weight of $B$ in the ground state never falls below the mixing floor
\begin{equation}
\wm(g)=\frac12\Big[1-\big(1+e^2g^2\big)^{-1/2}\Big]
\label{eq:wmin}
\end{equation}
before rising through one half at $\pd$ [Fig.~\ref{fig:core}(b)].

Both hold in the exact networks of four and six oscillators~\cite{Long}. The median shift $\ps-\pd$ is $0.80$, $0.45$ and $0.24$ for $h=1$, $0.7$ and $0.5$, where the minimum gap is smaller than the coupling at the crossing by factors of $2.3$, $1.9$ and $1.4$; Eq.~\eqref{eq:W}, with $v$, $\Dd$ and $\kappa$ taken at $\pd$, reproduces this displacement to within $0.02$--$0.05$ in pump. The weight of $B$ has its minimum at $\pd-1/\kappa$, with the value of Eq.~\eqref{eq:wmin} to a median $0.006$; both configurations are formed wells there, joined by tunneling. The median $g$ is $3.7$ at $h=1$ and $1.5$ at $h=0.5$, for which $\wm=0.45$ and $0.38$: at present nonlinearities most crossings are far from the Landau--Zener limit. Since $g\propto\Dd$ at fixed classical geometry, that limit is approached as $h\to0$ and, at fixed $h$, with the depth of the crossing; at $h=0.7$ the median $g$ falls from $3.7$ for $\Sp<2$ to $0.45$ for $\Sp\ge4$, at both sizes.

\emph{The sweep.}---The test is the exact closed-system sweep of the whole network from the vacuum, $p=p_{\mathrm f}t/T$ with $p_{\mathrm f}=7$ and $T=20$--$1300$ in units of $1/K$, for four oscillators at $h=1$, $0.7$ and $0.5$ and six at $h=1$. The two-level Hamiltonian $H=\tfrac12[\varepsilon(p)\sigma_z+\Dc(p)\sigma_x]$ with the measured curves, propagated along the same schedule in the configuration basis (whose slow rotation with $p$ we neglect), gives the exact failure probability $\Pf$ with a median $|\ln(P^{(2)}_{\mathrm{fail}}/\Pf)|$ of $0.025$ for four oscillators and $0.015$ for six, against $0.27$ for a Landau--Zener sweep through the exact minimum gap with slope $v_{\mathrm{LZ}}$.

The speed of a sweep is measured by $\Lambda=T/T_\times$, $T_\times=vp_{\mathrm f}/\Dd^2$, the Landau--Zener adiabaticity of the coupling at the crossing, and Eqs.~\eqref{eq:W} and \eqref{eq:wmin} separate three regimes [Fig.~\ref{fig:core}(c)]. A slow sweep fails by the excitation it leaves at the minimum gap. A local Landau--Zener approximation about $\ps$ gives the exponent $-\ln\Pf=\pi\Dmin^2T/(2v_{\mathrm{LZ}}p_{\mathrm f})=\tfrac\pi2\,r(g)\Lambda$ with $r=(1+W/2)\,e^{-W}/\sqrt{1+W}$, which is $0.31$ at $g=1.5$ and $0.11$ at $g=3.7$; for $g\le3.7$ it differs by less than $1.6\%$ from the exponent of this two-level model given by the complex zero of the gap~\cite{Dykhne1962,DavisPechukas1976,Long}; the slope found in the exact sweeps is $v_{\mathrm{LZ}}$, $1.3$--$2.3$ times the diabatic slope $v$. A sweep too fast for the minimum gap but slow enough to follow the ground state as far as $\pd-1/\kappa$ keeps the weight it has there, as in the adiabatic-impulse description of Landau--Zener sweeps~\cite{Damski2005}, so $\wm(g)$ estimates its success. A still faster sweep leaves the ground state earlier, where the weight of $B$ is larger.

A two-gap-scale crossing therefore exhibits two-level nonmonotonic annealing. A sweep of intermediate speed is slow enough to localize into configuration $A$ ahead of the crossing yet too fast to tunnel out at $\ps$, whereas a faster sweep outruns this localization. Instance \#771 at $h=0.5$ ($g=0.10$) succeeds with probability $0.36$ at $T=20$, where the Landau--Zener estimate from its minimum gap is $5\times10^{-4}$, with $0.009$ at $T=320$, a factor of 40 lower, and with $0.03$ at $T=1300$ ($\wm=0.017$; interference with the passage that follows lowers the minimum below it); the two-level model with the measured curves follows the whole fall. On the eleven deep four-oscillator crossings whose success falls over at least a factor of four in $T$, the lowest success lies within $0.02$ of $\wm(g)$, at a median distance of $0.008$ [Fig.~\ref{fig:core}(d)]. For $g>1$, three quarters of the crossings, $\wm\ge0.33$ and the fall is shallow: sweeps with $\Lambda<0.3$ reach a median success near $0.4$, against $0.18$ for $g<0.5$, and those with $\Ps\le0.35$ succeed a median $3.5$ times more often than the minimum gap predicts. The outcome of such a sweep is decided early; the population of $B$ reaches its final value a median $1.4$ pump units before $\pd$. All this requires sweeps that pass the bifurcation within the two lowest levels; the fastest ones here leave up to $0.15$ of the population outside them, and for $T\to0$ the success tends to $2^{-(n-1)}$~\cite{Long}.

For a schedule, this means slowing down at $\ps$. Half of $T$ spent around $\ps$ raises the success of intermediate sweeps by a median $0.15$, whereas the same window around $\pd-1.75$ lowers the success of slow and intermediate sweeps, because the minimum gap is then traversed faster.

\begin{figure}[t]
\centering
\includegraphics[width=\columnwidth]{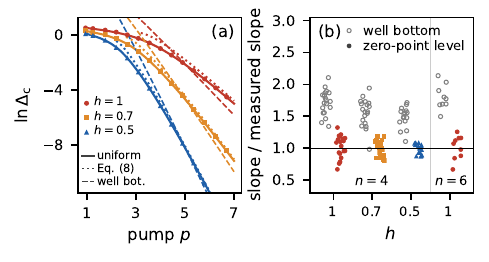}
\caption{Origin of the coupling curve. (a) One Kerr oscillator, $\Delta_1=0.8$: exact splitting $\Dc$ of its sign states (symbols), uniform quantization (solid), Eq.~\eqref{eq:LL} (dotted) and the well-bottom exponent $-2\SE/h$, shifted onto the exact curve (dashed). (b) Pump slope of $\ln\Dc$ over the measured slope, all deep crossings: well-bottom exponent (open) and Eq.~\eqref{eq:LL} (filled).}
\label{fig:coupling}
\end{figure}

\emph{The curves from the landscape.}---Tunneling from $A$ to $B$ at energy $E$ runs along a path with imaginary momentum $\bm y=i\bm\eta$ and costs the action~\cite{BanksBenderWu1973,Coleman1977}
\begin{equation}
\SE(E)=\min_{\mathcal C:A\to B}\int_{\mathcal C}\bm\eta\cdot d\bm x,\qquad V-G(\bm x,\bm\eta)=E,
\label{eq:SE}
\end{equation}
where $G=\bm\eta\cdot M\bm\eta-\tfrac K2\sum_i\eta_i^4$ and $M=\mathrm{diag}(\Delta_i+p+Kx_i^2)-\xi_0J$ carry the position-dependent mass and the quartic kinetic term of the KPO. For $h\to0$ the splitting scales as $e^{-2\SE/h}$ with $E$ at the well bottoms; at $h\le0.35$, $\ln\Dmin$ follows $-2\SE/h$ with slope $0.986$ (95\% interval $[0.974,1.002]$)~\cite{Long}.

At $h=0.5$--$1$ the coupling falls along the pump at only $0.58$--$0.66$ of the rate $2\partial_p\SE/h$. The difference is the zero-point energy: a configuration tunnels from its lowest level, which is a sizeable fraction of the barrier and rises with the pump as the wells stiffen, so the action seen by the state grows more slowly than the barrier. The standard double-well splitting~\cite{LandauLifshitzQM,Garg2000} at the zero-point level,
\begin{equation}
\Delta_{\mathrm{LL}}=\frac{\omega}{\pi}\Big[1+e^{4\SE(E_0)/h}\Big]^{-1/2},\qquad E_0=\bar V+\tfrac12h\omega,
\label{eq:LL}
\end{equation}
with $\bar V$ the mean of the two minima and $\omega$ the frequency, in units of $K$, of the well mode along the tunneling direction, decays at $0.93$--$1.17$ of the measured rate, where the well-bottom exponent gives $1.5$--$1.8$ [Fig.~\ref{fig:coupling}(b)]. Splittings measured on a single Kerr cat~\cite{Venkatraman2024} at $\Delta_1<-Kh$, where two tunneling paths interfere, decay along the squeezing drive at $0.44$--$0.68$ of the well-bottom rate; quantizing the level through the two saddles of that regime gives the 118 measured splittings to a median $4\%$ and their zeros at the observed degeneracies~\cite{Long}.

The harmonic level of Eq.~\eqref{eq:LL} is too high: at $\pd$ the true level lies less than one barrier quantum below the top. A uniform semiclassical quantization that holds through the barrier top~\cite{Connor1969,Child1974,ChildBook} gives the splitting of one oscillator within $4\%$ [Fig.~\ref{fig:coupling}(a)]; applied to the flipped oscillator of a single flip along the tunneling path of the classically relaxed network---path-uniform semiclassical tunneling---it gives the measured coupling within $2\%$~\cite{Long}. Two flips couple through single-flip intermediates, and second-order tunneling gives their coupling within $22\%$; for full-sweep prediction we use path-uniform tunneling for single flips and, for two flips, the resonance gap of at most three quantum oscillators (the flipped pair plus any soft neighbor) in the classically relaxed network.

\begin{figure*}[t]
\centering
\includegraphics[width=\textwidth]{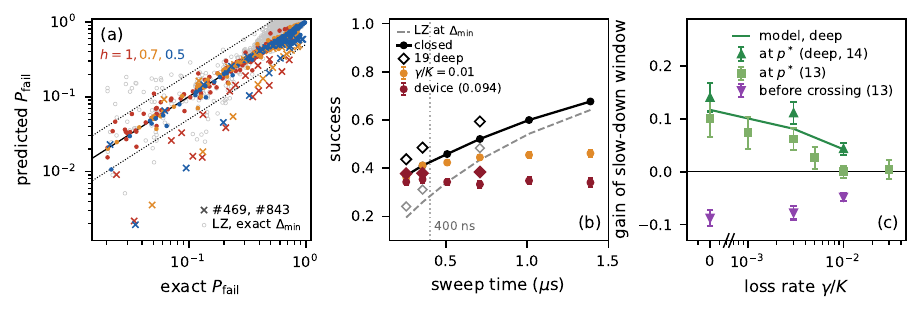}
\caption{Landscape prediction and photon loss. (a) Failure probability of 687 exact linear sweeps (four oscillators, deep crossings): two-level model with landscape-predicted curves (filled; crosses: \#469 and \#843, Ref.~\cite{Long}) and Landau--Zener with exact $\Dmin$ (open); lines: equality and factors of two. (b) Networks with the couplings and detunings of the device of Ref.~\cite{Yamaji2025PRApplied} ($h=1$): mean success of linear sweeps for closed network, $\gamma/K=0.01$, and device loss ($0.094$), with Landau--Zener at $\Dmin$ (dashed); circles: four crossings, diamonds: 19 deep crossings (gray: Landau--Zener); dotted vertical line: $400$~ns device ramp. (c) Success gained by a slow-down window at $T=50$: at $\ps$ for 14 deep crossings and for 13 crossings of mixed depth, and before the crossing for the latter; symbols: trajectories, line: model for deep crossings.}
\label{fig:law}
\end{figure*}

For the level difference we follow each branch with a mean-field product state, matching the measured $\varepsilon(p)$ with an rms error of $0.02$--$0.05$. Without diagonalizing the network, the two landscape-derived curves place $\ps$ within a median $0.02$--$0.04$ in pump and give $\Dmin$ within $10\%$ for four and six oscillators. Fed into the two-level model, they predict the 687 exact sweeps of Fig.~\ref{fig:law}(a) with a median $|\ln(P_{\mathrm{pred}}/\Pf)|$ of $0.06$---$96\%$ within a factor of two---against $0.28$ for Landau--Zener with the exact minimum gap. Non-isolated crossings, flagged directly by the landscape, require more than two levels~\cite{Long}.

\emph{Photon loss.}---We model photon loss by jump operators $\sqrt\gamma\,\hat a_i$. On the flipped oscillators the amplitudes of $A$ and $B$ have opposite signs, so the jump imprints a relative sign on the two configurations and carries the network to odd parity. If the amplitudes are taken at the classical minima $\bm x_{A,B}$, the populations are untouched on average and the coherence between $A$ and $B$ decays at
\begin{equation}
\Gamma=\frac{\gamma}{2h}\sum_i\big(x_{A,i}-x_{B,i}\big)^2 ,
\label{eq:Gamma}
\end{equation}
a median $8\gamma$ at $\pd$ for $h=1$. Zero-point motion smears the amplitudes; the matrix elements of $\hat a_i$ between the exact configuration states of the two parity sectors yield $0.5$--$0.7$ of this rate where the coupling dominates. With them and the measured curves of both sectors the lossy sweep has a model without free parameters, which we test against quantum trajectories of the whole network at $h=1$~\cite{Long}.

Inside the pair, dephasing pulls $q=P_B/(P_A+P_B)$ toward $0.47$, by a fraction $0.32$ of its distance at $T=50$ and $\gamma/K=0.01$; the model gives $0.35$, the classical rate~\eqref{eq:Gamma} $0.58$. Jumps before the crossing, when single flips of $A$ are still close in energy, carry $6\%$ of the population out of the pair; later jumps transfer almost nothing. The total success thus converges on $0.30$--$0.37$, below one half.

A slow schedule reaches a success probability above one half by following the ground state coherently where $\Dc$ dominates, and dephasing suppresses this. On the deep crossings a window at $\ps$ gains $0.14$ at $T=50$ in the closed network, $0.11$ at $\gamma/K=0.003$ and $0.04$ at $0.01$ (model: $0.08$ and $0.04$) [Fig.~\ref{fig:law}(c)]. A fast sweep at $g>1$ ends with $q$ close to one half and has little such coherence: its $q$ changes by $-0.005$ on average, against $-0.05$ at $T=50$.

\emph{A present device.}---We also ran trajectories at the parameters of a superconducting KPO pair~\cite{Yamaji2025PRApplied} (Kerr coefficient $Kh/2\pi=12.6$~MHz, photon loss $\gamma/2\pi=1.2$~MHz or $0.094\,Kh$, coupling $6.9$~MHz, $12$--$16$ photons per oscillator). Applying these circuit parameters to our linear-pump protocol, we match the photon number at $h=0.5$ and the coupling at $h=1$, since both scale as $1/h$~\cite{Long}. At the loss rate of the device the mean success at $h=1$ stays at $0.33$--$0.35$ from $0.25$ to $1.4~\mu$s, where without loss it climbs from $0.37$ to $0.68$ [Fig.~\ref{fig:law}(b)]. On 19 deep crossings sweeps of $0.25$--$0.35~\mu$s succeed $14$--$22\%$ less often than in the closed network and $1.2$--$1.6$ times more often than the minimum-gap estimate; at $h=0.5$, where the cats are twice as large, such sweeps keep the success of the closed network, two to five times that estimate. Two statements are testable on four such oscillators. (i) Shortening the ramp does not lower the success of a hard crossing, and a fast sweep stopped and read out already holds $89$--$97\%$ of its final population of $B$ at $\pd-0.7$ ($h=0.5$, device loss). (ii) A slow-down window lowers the success before the crossing and raises it at $\ps$; at the device loss both windows change it by $0.00$--$0.04$, and the opposite signs return at $10$--$30$ times smaller loss.

In summary, a configuration crossing of a Kerr-cat quantum annealer is a two-gap-scale crossing set by a level difference and a zero-point tunnel coupling whose decay through the crossing is governed by $g$ rather than by $\Dmin$ alone. While $\Dmin$ still determines the local Landau--Zener adiabatic exponent and the optimal slow-down pump $\ps$, faster sweeps are bounded by the mixing floor $\wm(g)$, producing two-level nonmonotonic annealing; at present device loss slower ramps no longer raise success. Both curves follow quantitatively from the classical landscape---anchored by path-uniform semiclassical tunneling---without diagonalizing the network. Because Eqs.~\eqref{eq:W} and \eqref{eq:wmin} assume only a linear level difference and an exponentially decaying coupling, they apply to any annealer whose control parameter also separates the bit-encoding states. Our quantum checks cover four and six oscillators (seven in Ref.~\cite{Long}), while classical censuses over six to twelve oscillators show crossing prevalence rising from $12\%$ to $27\%$ at median depth $\Sp\approx1$~\cite{Long}; since $g$ falls with depth, crossings on both sides of $g=1$ should persist at larger scales, with the deepest entering $g<1$.

\begin{acknowledgments}
This study was financed in part by the S\~ao Paulo Research Foundation (FAPESP), Brazil, under Grants No.~2025/25586-5 (postdoctoral fellowship to Y.C.) and No.~2021/02120-0. The computations were performed on servers with eight NVIDIA RTX PRO 6000 and two NVIDIA GH200 GPUs.
\end{acknowledgments}
\section*{Data and code availability}
Instance sets, per-instance results, and code are available on GitHub at \url{https://github.com/yaochengchen/kpo-configuration-crossings}.
\bibliography{msbqa_paper3}
\end{document}